\documentclass{achemso}
\usepackage[version=3]{mhchem} 
\usepackage{amssymb}
\usepackage{pdfpages}

\author{Dmitry A. Kuzmin}
\email{kuzminda@csu.ru}
\affiliation[CSU]
{Department of Radio-Physics and Electronics, Chelyabinsk State University, Chelyabinsk, Russia}
\author{Evgeny G. Ekomasov}
\author{Ildus F. Sharafullin}
\affiliation[UUST]
{Ufa University of Science and Technology, Ufa, Russia}
\author{Igor V. Bychkov}
\affiliation[CSU]
{Department of Radio-Physics and Electronics, Chelyabinsk State University, Chelyabinsk, Russia}

\title[An \textsf{achemso} demo]
  {Phase-Programmable Nonlinear Magnonic Logic Enabled by Localized Spin Excitations in Magnetic Nanoparticle Chains}

\begin{document}

Funding: Research was carried out with support of Ministry of Science and Higher Education of the Russian Federation within the framework of State Assignments No. 075-00188-26-00.


\begin{tocentry}

\includegraphics[scale=0.45]{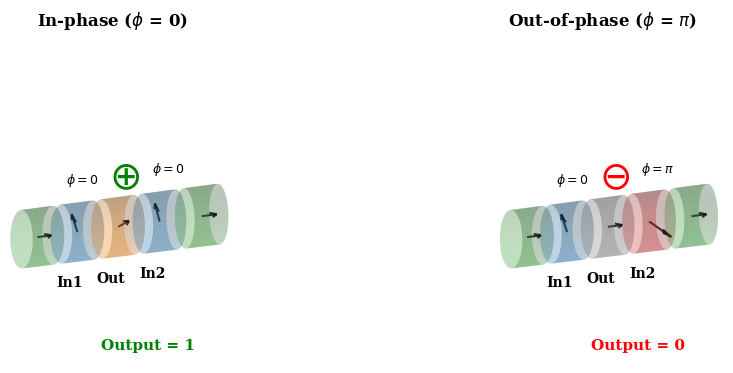}

\end{tocentry}

\begin{abstract}
  Continuous phase control of nonlinear spin dynamics offers a promising route toward programmable magnonic information processing beyond conventional wave-interference schemes. Here, we demonstrate that the relative phase between neighboring localized nonlinear spin excitations acts as an independent control parameter governing dipolar energy transfer and localization in finite chains of magnetic nanoparticles. By numerically solving the Landau–Lifshitz–Gilbert equation for dipolar-coupled single-domain nanocylinders, we show that Gilbert damping induces a gradual evolution of the excitation frequency, while the relative phase continuously modulates the efficiency of nonlinear energy localization through constructive and destructive dipolar interactions. The resulting phase-dependent response is characterized by pronounced variations in both precession amplitude and instantaneous frequency, revealing a deterministic relationship between phase and localized magnetic dynamics over the excitation lifetime. We further demonstrate that this continuous phase-controlled nonlinear response naturally enables digital functionality by implementing a bias-field-free magnonic XNOR gate, in which logic states emerge as selected operating points of the underlying phase-dependent energy localization mechanism. These results establish phase engineering as a general strategy for programming localized nonlinear magnonic states and introduce a versatile platform for phase-programmable nanomagnetic computing based on long-range dipolar interactions.
\end{abstract}

\newpage

\section{Introduction}
Modern magnonics seeks information-processing paradigms that combine the energy efficiency of spin-wave transport with the scalability and robustness required for nanoscale computing \cite{Lenk_PhysRep, Chumak_NatPh, Zenbaa_SciAdv, Nikitov_Physics-Uspekhi}. While considerable progress has been achieved in wave-based magnonic logic  \cite{Kohda_APL, Khitun_APL}, most existing architectures encode information through wave amplitude or interference during propagation, making their operation sensitive to phase coherence, propagation losses, and device geometry  \cite{Gallardo_ACSNano, Stenning_ACSNano, Zenbaa_SciAdv, Imre_Science, Bhanja_NatNanotechn, Edwards_CommPhys}. Developing alternative approaches in which information is processed locally, without relying on long-distance spin-wave transport, therefore represents an important challenge for next-generation nanomagnetic computing.

Localized nonlinear spin excitations provide a fundamentally different route for magnonic information processing. Instead of transporting information through propagating waves, these excitations confine magnetic energy within a few strongly excited nanoparticles, where nonlinear dynamics dominates over linear wave propagation. Such localized states, commonly referred to as discrete breathers \cite{Flach_PhysRep_2008, Aubry_PhysD_1997, Campbell_PhysToday, Dmitriev_Physics-Uspekhi}, emerge naturally from the interplay between lattice discreteness and magnetic nonlinearity and have been predicted in a broad range of magnetic systems \cite{Lai_PhysRep_1999, Schwarz_PhysRevLett_1999, Sato_Nature_2004, Zolotaryuk_PhysRevB_2001, Khalack_Chaos_2003, Djoufack_Chaos_2016, Bostrem_PhysRevB_2021, Bostrem_PhysRevB, Khymyn_PRB, Kosevich_PhysRep}.

Beyond their existence, an equally important question concerns how localized nonlinear states can be manipulated in a deterministic and programmable manner. In densely packed nanomagnetic arrays, long-range dipolar interactions provide a natural coupling mechanism between neighboring localized excitations. Unlike exchange coupling, dipolar interactions depend not only on geometry but also on the instantaneous phase of magnetization precession, suggesting that phase itself may serve as a continuous control parameter for nonlinear energy localization. Despite this possibility, phase-controlled nonlinear dynamics in dipolar-coupled magnetic nanoparticle arrays has remained largely unexplored \cite{Pylypchuk_LowTempPhys_2015, Dzian_JETP_2013, Ambarov_PhysRevE_2023, Kuzmin_JMMM_2025_1, Kuzmin_JMMM_2025_2, Cowburn_Science}.

Recent advances in nanomagnetic logic \cite{Niemier_JPhysCondMat, Gypens_PhysRevAppl, Edwards_IEEETransCompAidDes}, magnetic quantum cellular automata \cite{Imre_Science, Cowburn_Science, Jaiswal_IEEEEmbedSysLett}, and magnonic circuits \cite{Khitun_JPhysD} have demonstrated that magnetic degrees of freedom can successfully perform digital computation. However, these approaches predominantly exploit static magnetization states or propagating spin waves. Whether localized nonlinear excitations can provide an alternative computational paradigm based on continuous phase programming rather than wave propagation remains an open question.

Here, we demonstrate that the relative phase between neighboring localized nonlinear spin excitations constitutes an independent programming variable for controlling nonlinear dipolar energy transfer in magnetic nanoparticle chains. By solving the Landau–Lifshitz–Gilbert equation for finite dipolar-coupled arrays, we reveal a continuous phase dependence of energy localization and frequency evolution. We further show that digital logic naturally emerges from this continuous nonlinear response by realizing a bias-field-free magnonic XNOR gate, where logical states correspond to distinct operating regimes of the underlying phase-controlled dynamics. Rather than introducing an isolated logic element, our work establishes a general mechanism for programming localized nonlinear magnonic states through phase engineering, opening opportunities for scalable nanomagnetic information processing based on long-range dipolar interactions. Digital logic represents only one possible operating mode of a more general phase-programmable nonlinear magnonic platform compatible with existing nanofabrication techniques \cite{Samardak_Small, Ozkale_ACSApplMater}. 

\section{Physical Model}
To investigate continuous phase control of localized nonlinear magnetization dynamics, we consider a finite one-dimensional array of identical dipolar-coupled magnetic nanocylinders serving as a minimal model of a programmable nanomagnetic architecture. Each nanocylinder is assumed to remain in a single-domain state and is therefore described within the macrospin approximation. This geometry provides long-range dipolar coupling while preserving strong nonlinear localization, making it an ideal platform for exploring phase-controlled energy transfer between neighboring localized excitations. Each nanocylinder has a radius $R$, and length $L$. The chain is aligned along the $x$-axis (see Fig.~\ref{fig:Fig1}). Unlike propagating spin-wave devices, the present architecture processes information locally through the interaction of strongly excited neighboring nanoparticles. Consequently, the relative phase of the magnetization precession becomes an intrinsic control variable determining the efficiency of nonlinear dipolar coupling. The magnetization dynamics is described by the Landau–Lifshitz–Gilbert equation:

\begin{figure}
\centering
\includegraphics[scale=0.7]{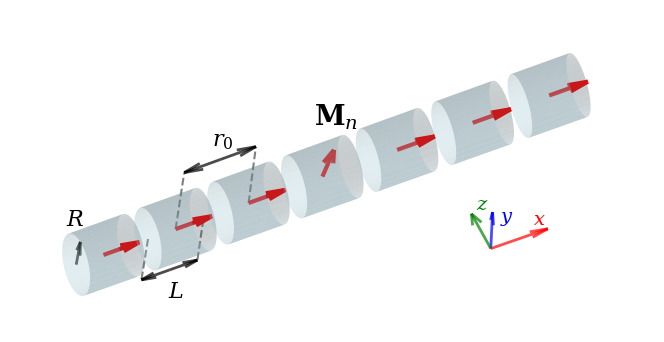}
\caption{\label{fig:Fig1} Physical platform for phase-programmable nonlinear magnonics. A finite chain of dipolar-coupled single-domain magnetic nanocylinders supports localized nonlinear spin excitations whose interaction is governed by the relative phase of their magnetization precession. The absence of an external bias field enables direct investigation of phase-controlled dipolar energy localization.}
\end{figure}

\begin{eqnarray}
\frac{d\mathbf{M}_n} {dt} =&& -|\gamma| \left[ \mathbf{M}_n \times \mathbf{H}_{eff,n} \right] + \frac{\alpha}{M_s} \left[ \mathbf{M}_n \times \frac{d\mathbf{M}_n} {dt} \right]
\label{eq:Eq1}.
\end{eqnarray}

In Eq.(\ref{eq:Eq1}) $\gamma$ is a gyromagnetic ratio, $\alpha$ is a unitless dissipation parameter, $M_s$ is the saturation magnetization. Due to the negative value of the gyromagnetic ratio, relaxation parameters with opposite signs are determined \cite{Gilbert2004, Bertotti2009}. The nanoparticles are assumed to be fabricated from a soft magnetic material such as Permalloy ($M_s = 8 \cdot 10^5$ A/m, $\alpha = 0.01$). For the considered dimensions  ($R$ $<$ 18 nm, $L >$ 50 nm), the particles remain single-domain, justifying the macrospin approximation. The corresponding hierarchy of magnetic energy scales confirms that dipolar and demagnetizing fields dominate over crystalline anisotropy and thermal fluctuations (Supporting Information, Section S1). 

The long-range character of the dipolar interaction plays a central role in the present work. Because the dipolar field depends on the instantaneous orientation of neighboring magnetic moments, the interaction strength is inherently phase sensitive. As a consequence, the relative phase between localized excitations continuously modifies the effective magnetic field acting on each nanoparticle, providing the physical basis for phase-programmable nonlinear dynamics explored below.

An effective field acting on $n$-th cylinder $\mathbf{H}_{eff,n}$ comprises the demagnetizing field (characterized by factors $N_{||}$ along the chain and $N_{\perp}$ perpendicular to it) and the long-range dipolar fields from the other particles, with the coupling strength governed by the geometrical parameter $\beta = R^2L/(4r_0^3)$. To facilitate numerical integration, the Landau–Lifshitz–Gilbert equation is rewritten in dimensionless form using the scaled time $\tau = \gamma M_s t / (1+\alpha^2)$ and normalized magnetization $\mathbf{m_n} = \mathbf{M_n}/M_s$. The resulting system of equations, together with the explicit expressions for the effective field components, is given in the SI (Sec. S2). The characteristic frequency scale is $\gamma M_s / (1+\alpha^2) = 2 \pi f_0$, $f_0 \approx 28$ GHz. 

Numerical integration was carried out using the explicit Runge–Kutta method of order 5(4) (scipy.integrate.solve\underline{ }ivp) with absolute and relative tolerances set to $10^{-9}$ and $10^{-6}$, respectively. The convergence of the solution was carefully checked by systematically reducing the tolerances by factors of 10 and 100; no appreciable differences in the magnetization dynamics were observed (see Methods secition for details).

The numerical experiment was carried out as follows: the number of nanoparticles in the chain, the coordinates of each nanoparticle, its demagnetization factors, saturation magnetization and simulation time were specified, and the magnetizations of all nanoparticles were specified as the initial condition, after which the simulation was started. To simulate a discrete breather, the initial state of several nanoparticles from the center of the chain was significantly different from the equilibrium state: in the equilibrium state, the magnetization of all nanoparticles is directed along the chain (along the $x$ axis), the initial orientation of the magnetization of the central nanoparticles was set close to the orientation along the $z$ axis, with a small but non-zero $x$-component of the magnetization.

\section{Results and Discussion}

Using the numerical scheme described above, we now explore the nonlinear magnetization dynamics of the dipolarly coupled chain. The simulations were performed for a fixed dipolar coupling strength $\beta \approx$ 0.01 and damping $\alpha \approx$ 0.01, unless otherwise stated. We begin by examining the dynamics of a single excited nanoparticle to identify the signatures of dissipation-driven frequency drift. We then extend the analysis to two simultaneously excited particles, revealing the crucial role of their relative phase. Finally, we demonstrate how this phase sensitivity can be exploited to realize a functional XNOR logic element.

\subsection{Formation of localized nonlinear magnonic states}
We first establish the formation and stability of a localized nonlinear magnonic state that serves as the elementary building block of the proposed phase-programmable computing platform. To isolate the intrinsic dynamics, only the central nanoparticle (\(n = 15\)) of a finite chain (\(N = 30\)) is initially excited, whereas all remaining particles are prepared in the magnetic ground state. The excitation amplitude is controlled through the initial magnetization \(\mathbf{m}_{\mathrm{cent}}(0) = (\sqrt{1 - M_{z0}^2}, 0, M_{z0})\), with \(M_{z0} = 0.8\) or \(0.9\) allowing us to investigate how nonlinear localization evolves in both conservative (\(\alpha = 0\)) and dissipative (\(\alpha = 0.01\)) regimes while fully retaining long-range dipolar coupling (\(\beta \approx 0.01\))

The existence of a localized nonlinear state can be understood from the interplay between magnetic nonlinearity and dipolar coupling. In the anticontinuum limit (\(\beta \to 0\)), the dynamics of an isolated nanoparticle admits an analytical solution (Supporting Information, Sec. S3), revealing a gradual damping-induced evolution of the longitudinal magnetization:

\[
m_x(\tau) = \left[1 + C e^{-2\alpha\Delta\tau}\right]^{-1/2},
\]

where \(\Delta = N_\perp - N_\parallel > 0\) and \(C\) is determined by the initial conditions. Consequently, the nonlinear precession frequency \(\omega_0(\tau) \approx \Delta m_x(\tau)\) increases continuously during relaxation. 

Introducing dipolar coupling does not qualitatively alter this relaxation mechanism but shifts the entire nonlinear frequency branch through the additional effective field generated by neighboring nanoparticles (effectively shifting the demagnetizing factor to \(\Delta_{\mathrm{eff}} = \Delta + 2\beta S_0\), where \(S_0 = 2\zeta(3) \approx 2.404\)) (see SI Sec. S4 and S5). Consequently, the localized excitation preserves its nonlinear character while becoming inherently sensitive to interactions with nearby oscillators, providing the physical basis for the phase-controlled coupling explored in the following sections. 

\begin{figure}
\centering
\includegraphics[scale=0.3]{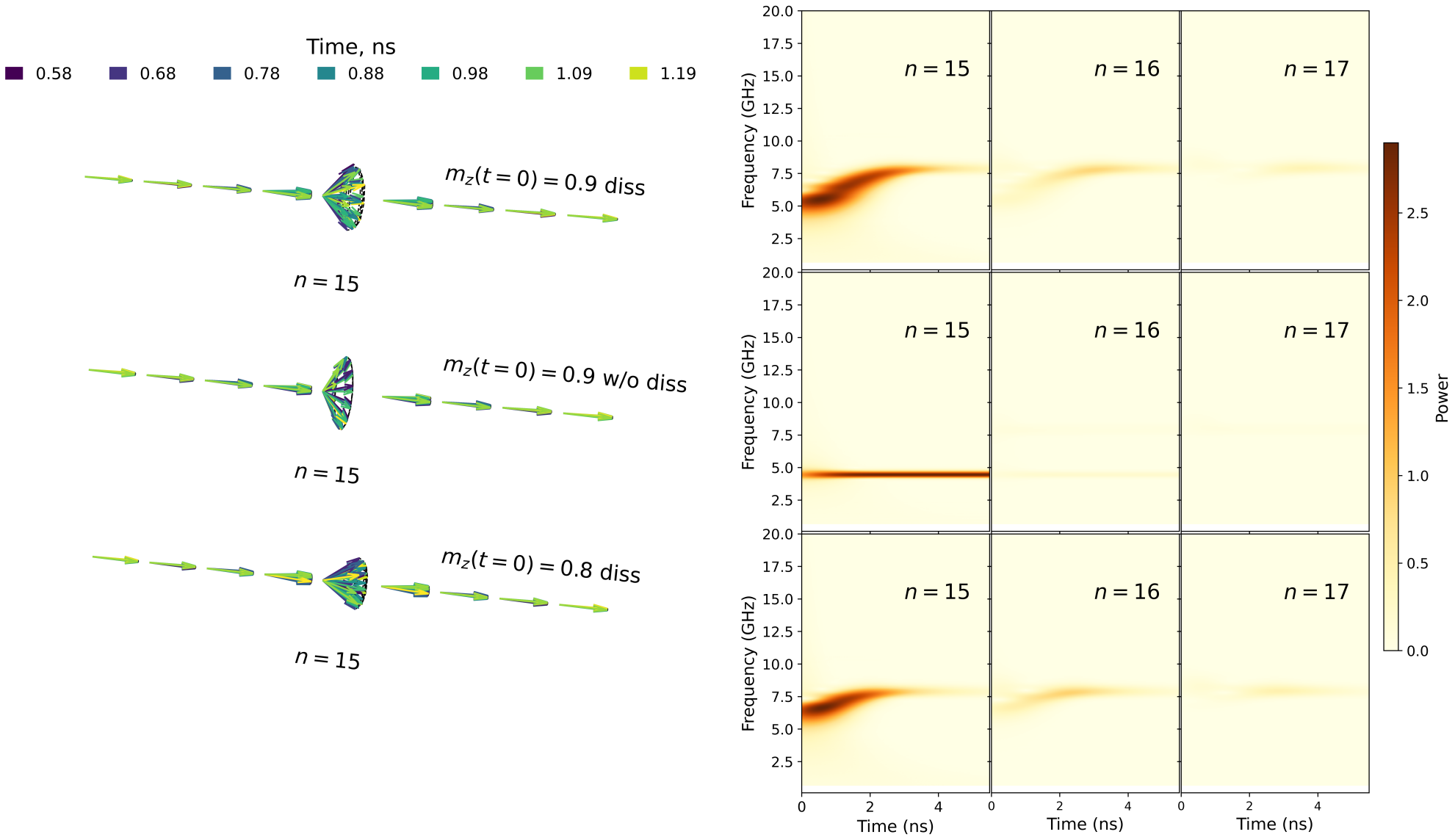}
\caption{\label{fig:Fig3} Time snapshots and the wavelet amplitude spectra (Morlet wavelet) of the transverse magnetisation \(m_y\) for the central particle ($n$ = 15) in a chain of 30 nanoparticles. The central particle is initially excited with \(m_{z}(t=0)=0.9\) or \(m_{z}(t=0)=0.8\). Conservative case (w/o diss) corresponds to $\alpha = 0$ , while dissipative one (diss) was modeled with $\alpha = 0.01$. Colour bar indicates wavelet power relative to the maximum. In the conservative runs the precession frequency is constant. Damping induces a gradual increase of the frequency due to the relaxation of \(m_x\) towards unity. Animations are included in Supporting Information.}
\end{figure}

The localized nature of the excitation is confirmed by its spectral position with respect to the linear spin-wave continuum. The linear spin-wave spectrum occupies a finite band from \(\omega_{min} \approx \Delta + 3\beta\) to \(\omega_{max} \approx \Delta + 7.2\beta\) (see SI Sec. S4). For a strongly excited particle, the instantaneous nonlinear precession frequency \(\omega_0(\tau) \approx \Delta_{\mathrm{eff}} m_x(\tau)\) remains below the linear band as long as \(m_x\) is sufficiently small (see SI Sec. S5). The resulting spectral gap suppresses resonant energy transfer to propagating magnons, thereby stabilizing a localized nonlinear mode. As \(m_x\) relaxes towards unity due to damping, \(\omega_0(\tau)\) gradually increases and eventually enters the linear band, leading to the decay of the localized excitation and emission of propagating magnons. The analytical predictions are directly confirmed by the wavelet spectra shown in Fig.  \ref{fig:Fig3}. 

In the absence of damping (\(\alpha = 0\)), the nonlinear precession frequency remains constant throughout the simulation, producing the horizontal spectral trace observed in Fig. \ref{fig:Fig3}. The slight upward shift relative to the isolated-particle prediction (approximately 4.0 GHz for \(M_{z0} = 0.9\)) originates entirely from the static dipolar field generated by neighboring nanoparticles (the term \(2\beta S_0\)). Since neither the oscillation amplitude nor the effective field evolves in time, no frequency drift occurs.

When damping is introduced (\(\alpha = 0.01\), Fig. \ref{fig:Fig3}), the localized excitation exhibits a deterministic upward frequency evolution that directly reflects the gradual relaxation of the nonlinear state. For \(M_{z0} = 0.9\), the initial frequency (\(\approx 5.0\) GHz) increases to about 8 GHz within 2.5 ns, while for \(M_{z0} = 0.8\), the drift is less pronounced (from 6.5 to 8 GHz) but the lifetime is shorter (\(\approx 1.8\) ns). This behavior is consistent with the analytical prediction for \(m_x(\tau)\) after replacing \(\Delta\) by \(\Delta_{\mathrm{eff}}\) (see SI Sec. S6 for the effective field analysis). The frequency drift arises from the damping-induced relaxation of \(m_x\) towards unity; the instantaneous frequency at any time is proportional to \(m_x(\tau)\), which slowly increases.

The wavelet power decays with time due to damping, with the decay rate depending on the instantaneous frequency (as derived in SI Sec. S5). The signal remains detectable for the entire 5 ns window, confirming that the damping is weak enough to allow for multiple precession periods — a necessary condition for observing nonlinear localization. After the localized oscillation annihilates, linear magnons are emitted in the form of a wavepacket propagating along the chain.

The formation of a robust localized nonlinear state establishes the elementary dynamical unit of the proposed phase-programmable magnonic architecture. Having identified its intrinsic relaxation dynamics, we next examine how two such localized states interact through phase-sensitive dipolar coupling, giving rise to programmable nonlinear energy localization.

\subsection{Phase-programmable interaction of localized nonlinear states}

Having established the intrinsic dynamics of an isolated localized nonlinear state, we next examine how two neighboring excitations interact through long-range dipolar coupling. This configuration represents the elementary interaction unit of the proposed phase-programmable magnonic architecture, where the relative phase between adjacent localized states determines the efficiency of nonlinear energy transfer. To maximize the interaction strength, two neighboring nanoparticles (\(n = 15\) and \(n = 16\)) are simultaneously excited, corresponding to the minimum possible separation within the chain.

The initial magnetization vectors are prepared as $\mathbf{m}_{15}(0) = \left(\sqrt{1 - m_{\perp0}^2},\, 0,\, m_{\perp0}\right)$, $\mathbf{m}_{16}(0) = \left(\sqrt{1 - m_{\perp0}^2},\, m_{\perp0}\sin\phi,\, m_{\perp0}\cos\phi\right)$, with \(m_{\perp0} = 0.8\), where \(\phi\) denotes the initial phase difference between the transverse magnetization components. All remaining nanoparticles are initialized in the magnetic ground state, while the dipolar interaction (\(\beta \approx 0.01\)) and weak Gilbert damping \(\alpha = 0.01\) are retained throughout the simulations. Varying only the phase difference allows the nonlinear dipolar interaction to be investigated under otherwise identical conditions.

\begin{figure}
\centering
\includegraphics[scale=0.3]{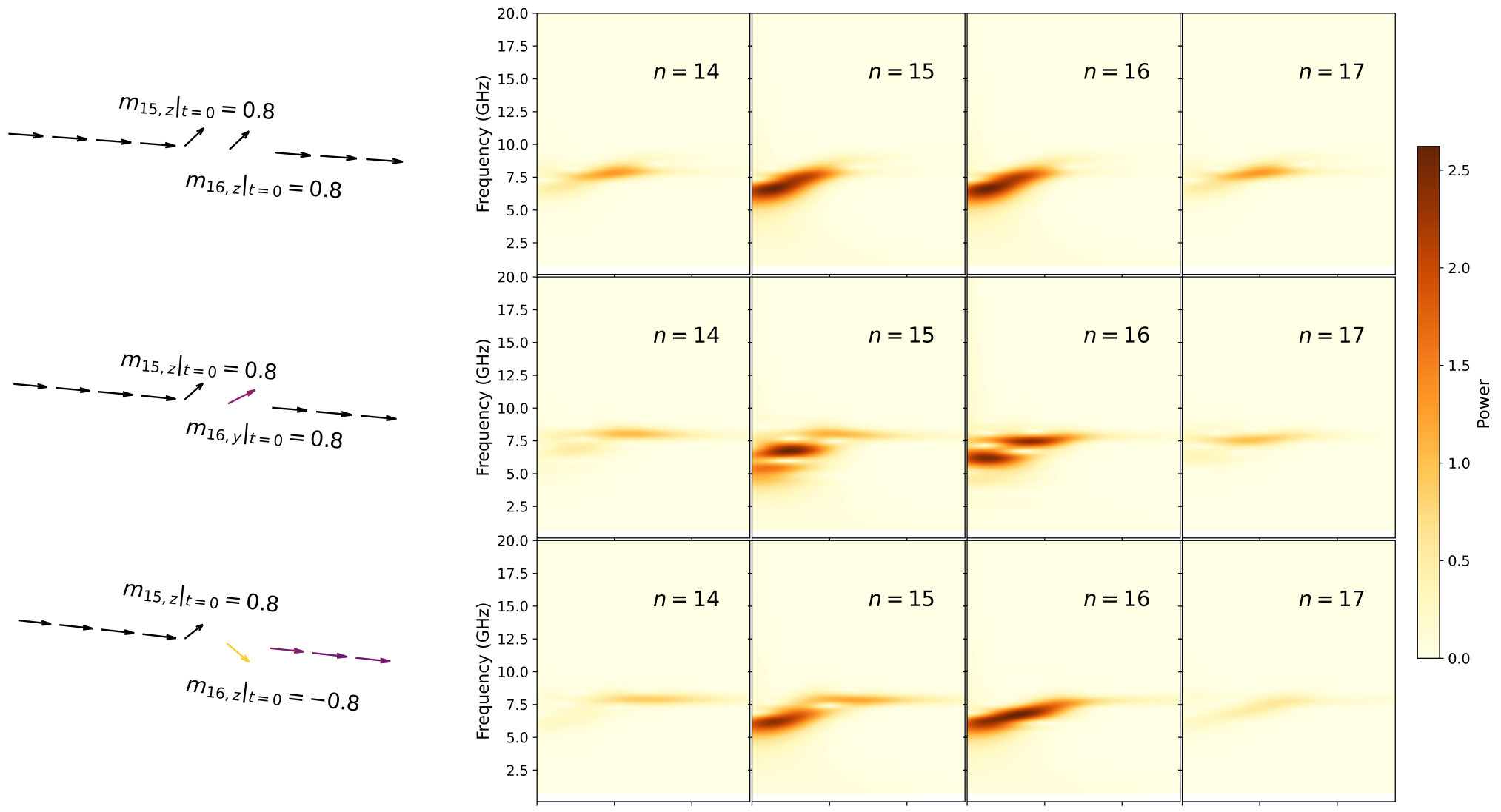}
\caption{\label{fig:Fig4} Phase-controlled interaction between two localized nonlinear excitations. The relative phase determines the efficiency of nonlinear dipolar coupling, leading to distinct frequency evolution, breather lifetime, and directional emission of linear magnons following breather decay. Animations are included in Supporting Information.}
\end{figure}

Figure \ref{fig:Fig4} demonstrates that the interaction between neighboring localized excitations is governed primarily by their relative phase. Although the initial amplitudes and spatial configuration remain identical, changing only \(\phi\) profoundly modifies both the nonlinear lifetime and the subsequent redistribution of magnetic energy within the chain. The observed response therefore identifies phase as an independent control parameter for localized nonlinear dynamics.  We introduce the transverse amplitude \(|\psi| = \sqrt{m_y^2 + m_z^2}\) for the two excited particles. For synchronous excitation \(\phi = 0\), both localized states evolve cooperatively, exhibiting frequency evolution and lifetimes comparable to the single-particle case. In contrast, anti-phase excitation \(\phi = \pi\), produces markedly asymmetric dynamics. One localized state rapidly loses stability and transfers its energy to propagating magnons, whereas the neighboring excitation remains localized for a substantially longer time. Consequently, the emitted spin-wave packet becomes strongly directional despite the geometrically symmetric structure.

The observed behavior reflects a fundamentally nonlinear form of phase-controlled dipolar interaction. Unlike conventional spin-wave interference, where phase modulates propagating waves, the present system operates through direct coupling between spatially localized nonlinear excitations. The relative phase continuously modifies the instantaneous dipolar field experienced by each nanoparticle, thereby altering the effective magnetic field, nonlinear precession frequency, and localization efficiency (see the effective field analysis presented in the SI (Sec. S5)). Consequently, phase acts as a genuine programming variable rather than merely defining an initial condition.

The wavelet spectra (Fig. \ref{fig:Fig4}) provide direct evidence of phase-dependent frequency evolution. In-phase excitation exhibits the largest frequency variation during relaxation, whereas increasing the phase difference progressively suppresses the nonlinear frequency evolution. For\(\phi = \pi/2\) and \(\phi = \pi\), the instantaneous frequency becomes nearly stationary, demonstrating that dipolar coupling effectively compensates the damping-induced evolution observed for a single localized state.

Comparison with the single-particle dynamics clearly demonstrates that the observed behavior cannot be attributed solely to Gilbert damping. Instead, the interaction between two precessing localized states introduces an additional phase-dependent contribution to the effective magnetic field, which either enhances or suppresses the intrinsic nonlinear relaxation. The strongest deviations occur for \(\phi = 0\) and \(\phi = \pi\), corresponding to constructive and destructive dipolar coupling, respectively.

More importantly, the results reveal that the relative phase continuously controls nonlinear dipolar energy localization without altering either the geometry or excitation amplitude of the system. Digital logic therefore emerges naturally as a particular operating regime of this continuous phase-dependent response rather than as an isolated functionality. In the following section, we exploit this mechanism to demonstrate a phase-programmable magnonic XNOR gate.

\subsection{XNOR functionality emerging from phase-programmable nonlinear dynamics}

Having established that the relative phase continuously governs nonlinear dipolar energy localization, we now demonstrate that digital logic naturally emerges from selected operating regimes of this continuous response. To this end, two input nanoparticles are positioned symmetrically around a central read-out nanoparticle, forming the elementary phase-programmable logic cell illustrated in Fig. \ref{fig:Fig5}. The initial magnetization of the two input particles is set to $\mathbf{m}_{14}(0)$ = $\left(\sqrt{1 - m_{\perp0}^2},\, m_{\perp0}\sin\phi_1,\, m_{\perp0}\cos\phi_1\right)$, $\mathbf{m}_{16}(0)$ = $\left(\sqrt{1 - m_{\perp0}^2},\, m_{\perp0}\sin\phi_2,\, m_{\perp0}\cos\phi_2\right)$, with \(m_{\perp0} = 0.8\), while the central particle and all others start from the ground state $\mathbf{m}_{15}(0)$ = \((1,0,0)\). For digital operation, two selected phase values ($\phi_i = 0$ and $\phi_i = \pi$) are used to represent binary inputs. Throughout this section the logical inputs correspond to selected values of the continuous phase variable introduced above, allowing direct comparison between analog phase programming and its digital implementation.

The central nanoparticle does not simply detect the superposition of two magnetic signals. Instead, it probes the phase-dependent nonlinear energy localization generated by the interaction of the two neighboring localized excitations. Constructive dipolar coupling transfers energy toward the read-out node, whereas destructive coupling suppresses this transfer, thereby transforming the continuously programmable nonlinear response into distinct digital output states.

\begin{figure}
\centering
\includegraphics[scale=0.75]{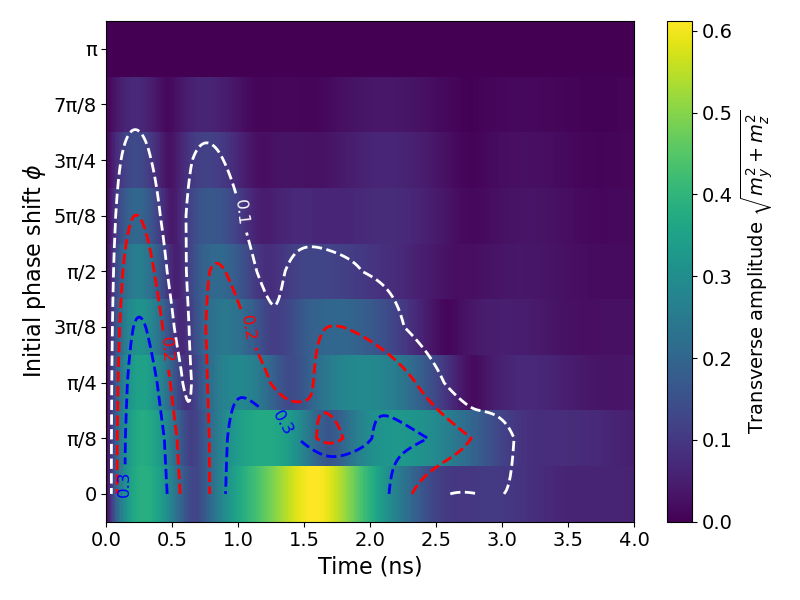}
\caption{\label{fig:Fig6} Continuous phase programming of nonlinear energy localization. The transverse amplitude of the read-out nanoparticle varies continuously with the relative phase of the neighboring localized excitations. The dashed contour illustrates possible thresholds yielding digital XNOR functionality.}
\end{figure}

The physical origin of this digital behavior is clarified by the continuous phase map shown in Fig. \ref{fig:Fig6}. It reveals that the nonlinear response is fundamentally continuous. Rather than switching abruptly between two states, the localized energy transfer evolves smoothly with the relative phase throughout the excitation lifetime. Consequently, digital logic corresponds only to thresholding selected regions of a broader phase-programmable nonlinear response.

\begin{figure}
\centering
\includegraphics[scale=0.25]{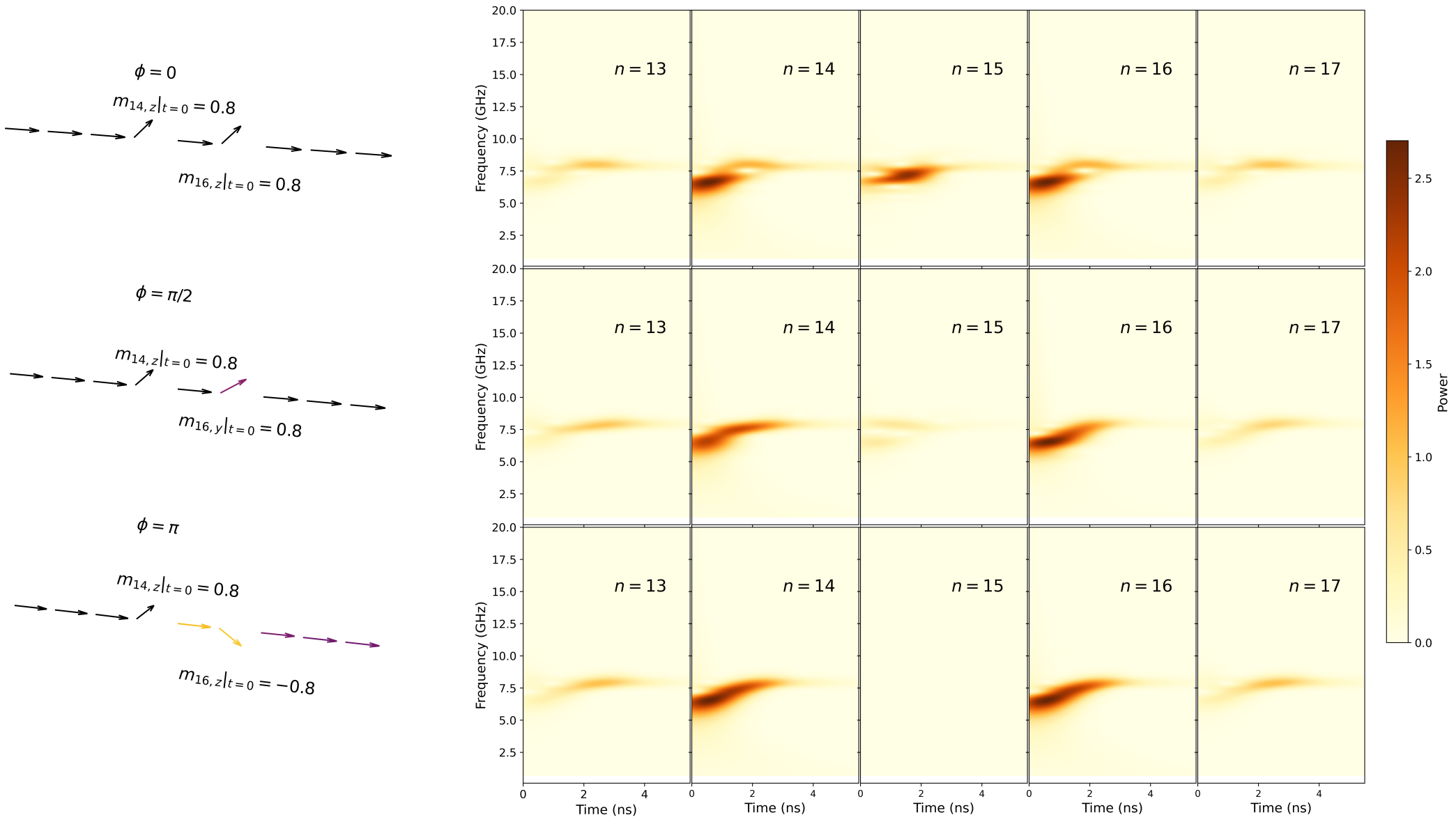}
\caption{\label{fig:Fig5} Digital logic emerging from phase-programmable nonlinear energy localization. Two localized excitations act as phase-programmable inputs, while the central nanoparticle converts the resulting nonlinear dipolar interaction into a measurable output signal.  Initial magnetization state and wavelet amplitude spectra of the transverse magnetisation \(m_y\) for the particles ($n$ = 13-17) in a chain of 30 nanoparticles. Two particles ($n$ = 14, 16) neighboring to the central one ($n$ = 15) are initially excited with $\mathbf{m}_{14}(0) = \bigl(\sqrt{1-0.8^2},\;0,\; 0.8\bigr),  \mathbf{m}_{16}(0) = \bigl(\sqrt{1-0.8^2},\;0.8\sin \phi,\;0.8\cos \phi\bigr), \phi = 0, \pi/2, \pi$. Animations are included in Supporting Information.}
\end{figure}

Figure \ref{fig:Fig5} demonstrates two distinct operating regimes of the continuous phase-controlled response. When both inputs share the same phase, nonlinear dipolar coupling efficiently transfers energy toward the central nanoparticle, producing a high-amplitude localized excitation. In contrast, opposite input phases strongly suppress energy transfer, leaving the central particle close to its equilibrium state.

Applying a simple amplitude threshold $|\psi| = 0.25$ at t$\approx$2 ns converts the continuous nonlinear response into the binary truth table summarized in Table 1, which corresponds to an XNOR (exclusive NOR) logic operation — the output is "1" when the inputs are equal, and "0" when they differ. 

\begin{table}
  \caption{Truth table of magnonic logic element}
  \label{tbl:tt}
  \begin{tabular}{|c|c|c|} 
\hline
Input 1 (\(n=14\)) & Input 2 (\(n=16\)) & Output (central particle amplitude) \\
\hline
"0" (\(m_z = -0.8\)) & "0" (\(m_z = -0.8\)) & "1" \\
"0" (\(m_z = -0.8\)) & "1" (\(m_z = 0.8\)) &  "0" \\
"1" (\(m_z = 0.8\)) & "0" (\(m_z = -0.8\)) & "0" \\
"1" (\(m_z = 0.8\)) & "1" (\(m_z = 0.8\)) & "1" \\
\hline
\end{tabular}
\end{table}

The contrast between the "0" and "1" output states is robust and persists for several nanoseconds, well within the lifetime of the localized excitation (see SI Sec. S5 for the estimated breather lifetime). 

The demonstrated operating principle does not rely on an external magnetic bias field or propagating spin waves. Instead, computation is performed locally through nonlinear dipolar interactions between neighboring localized excitations, providing a compact architecture for phase-programmable nanomagnetic computing. Although the present proof-of-concept operates on nanosecond time scales, the operating frequency can be further increased by optimizing material parameters and device geometry.

The proposed architecture is compatible with established nanofabrication and spintronic read-out techniques, including localized microwave excitation, spin-transfer torque, anomalous Hall detection, and magnon-mediated spin-current measurements. These capabilities suggest a potential route toward phase-programmable magnonic circuits based on localized nonlinear excitations.

Together, these results demonstrate that the XNOR gate is not an isolated logic implementation but a digital manifestation of a more general phase-programmable nonlinear magnonic response. The ability to continuously tune nonlinear localization through the relative phase provides a route toward computing architectures in which binary logic represents only one operating regime of a broader analog phase-programmable response.

\section{Methods}

The system of coupled ordinary differential equations describing the magnetization dynamics of the nanoparticle chain was integrated numerically using the explicit Runge–Kutta method of order 5(4) with adaptive step-size control, as implemented in the `scipy.integrate.solve\underline{ }ivp` function from the SciPy library \cite{Virtanen_NatMeth_2020}. This method, known as the RK5(4) scheme (or the Dormand–Prince pair), provides a balance between accuracy and computational efficiency by dynamically adjusting the time step to maintain the local error below user-defined tolerances.

All simulations were performed with absolute and relative tolerances set to \(10^{-9}\) and \(10^{-6}\), respectively. These values were chosen to ensure high numerical accuracy while keeping the computational cost manageable. To verify the convergence of the numerical solution, we performed additional simulations with tighter tolerances (relative tolerance reduced to \(10^{-8}\) and absolute tolerance to \(10^{-10}\)) and confirmed that no significant differences in the magnetization dynamics were observed. The total simulation time varied depending on the specific scenario: for the single-particle excitation, we integrated up to 5 ns (in physical units), while for the two-particle and logic-gate configurations, the integration was extended to 11.3 ns to capture the long-time relaxation and wavepacket emission.

The integration routine uses an initial time step of \(10^{-4}\) in dimensionless units. The step size is automatically adjusted by the solver to maintain the error tolerances; typical step sizes during the simulations ranged from \(10^{-6}\) to \(10^{-3}\) in dimensionless units, depending on the steepness of the magnetization gradients.

All simulations were performed for a chain of \(N = 30\) nanoparticles with periodic boundary conditions applied at the ends to minimize edge effects. The dipolar coupling strength was fixed at \(\beta = 0.01\), corresponding to cylinders with \(R/L \approx 0.36\). The demagnetizing factors were taken from \cite{Chen_IEEETransMagn}, yielding \(N_\parallel \approx 0.02\) and \(N_\perp \approx 0.49\), so that \(\Delta = N_\perp - N_\parallel \approx 0.47\).
The time-dependent spectral content of the magnetization dynamics was analyzed using the continuous wavelet transform (CWT) with a complex Morlet wavelet. This approach provides simultaneous temporal and frequency resolution and is therefore suitable for resolving the nonstationary precessional dynamics associated with damping-induced frequency shifts and nonlinear excitation decay.

The CWT was calculated using the PyWavelets package \cite{Lee_JOpenSourceSoft} with the complex Morlet wavelet $\texttt{cmor15.0-1.5}$. For each nanoparticle of interest, the time-dependent transverse magnetization component ($m_y(t)$) was used as the input signal. The wavelet coefficients were calculated according to
\[
W(a,b)=\frac{1}{\sqrt{a}}
\int_{-\infty}^{\infty}
s(t)
\psi^{*}\left(\frac{t-b}{a}\right) dt
\]
where (a) is the wavelet scale, (b) is the temporal position, and ($\psi^{*}$) is the complex conjugate of the mother wavelet. The Morlet wavelet is defined as
\[
\psi_0(\eta)=\pi^{-1/4}
\exp(i\omega_0\eta)
\exp(-\eta^2/2),
\]
where ($\eta$) is the dimensionless time coordinate and ($\omega_0$) is the central wavelet frequency.
Time array was expressed in nanoseconds. Consequently, the frequencies returned by PyWavelets are expressed in cycles per nanosecond, equivalent to GHz. No additional conversion using the characteristic precession frequency was therefore required for the frequency axis.

The quantity displayed in the wavelet maps was the magnitude of the complex wavelet coefficient, ($|W(a,b)|$). For visualization, the coefficient magnitude was evaluated for each nanoparticle and normalized to a common color scale within a given comparison set. The resulting time--frequency maps were plotted over the frequency interval relevant to the precessional dynamics, with the frequency axis restricted to (0.1)--(20) GHz.

For the figures showing the dynamics of a localized excitation, the wavelet analysis was performed for the target nanoparticle and its two nearest neighbors on each side. The corresponding signals were analyzed using the same wavelet parameters and sampling procedure, allowing direct comparison of the temporal evolution and spectral content of the localized excitation and the surrounding particles.

The wavelet maps were used to identify the instantaneous spectral ridge and its temporal evolution. In particular, an approximately horizontal ridge indicates a nearly constant precession frequency, whereas a systematic displacement of the ridge toward higher frequencies indicates the damping-induced frequency drift discussed in the main text.

The key parameters and their values used throughout this work:

- Saturation magnetization \(M_s = 8\times10^5\) A/m (Permalloy)

- Gilbert damping constant \(\alpha = 0.01\) (for dissipative simulations) or \(\alpha = 0\) (conservative reference simulations)

- Geometrical coupling parameter \(\beta = R^2L/(4r_0^3) \approx 0.01\)

- Demagnetizing factors \(N_\parallel \approx 0.02\), \(N_\perp \approx 0.49\), \(\Delta = N_\perp - N_\parallel \approx 0.47\)

- Characteristic frequency \(f_0 = \gamma M_s / (1+\alpha^2) \approx 28\) GHz

- Chain length \(N = 30\) nanoparticles

- Initial transverse amplitude \(m_{\perp0} = 0.8\) or \(0.9\)

- Simulation times are 11.3 ns

All dimensionless quantities were converted to physical units using the frequency scale \(f_0\) and the characteristic time scale \(t_0 = 1/(2\pi f_0) \approx 5.7\) ps.

\subsection{Conclusions}

We have demonstrated that nonlinear magnetization dynamics in dipole-coupled nanoparticle chains can be controlled by the relative phase of localized excitations, providing a continuous degree of freedom for programming nonlinear energy localization. Using a combination of analytical considerations and numerical simulations of the Landau--Lifshitz--Gilbert dynamics, we established a direct connection between damping-induced amplitude relaxation and the temporal evolution of the precession frequency.

For a single excited nanoparticle, the nonlinear precession exhibits a characteristic upward frequency drift as the longitudinal magnetization relaxes toward its equilibrium value. The long-range dipolar interaction produces an additional static frequency shift but does not change the underlying mechanism of the damping-induced frequency evolution. This establishes the single-particle dynamics as a reference state for understanding the interaction of multiple localized excitations.

For two simultaneously excited neighboring nanoparticles, we find that the relative phase provides an additional control parameter for the nonlinear dynamics. The phase-dependent dipolar coupling modifies both the amplitude evolution and the frequency drift of the localized excitations. In-phase excitation enhances nonlinear energy localization, whereas out-of-phase excitation suppresses it and can lead to asymmetric emission of propagating magnons after the localized state decays. Thus, the phase does not merely label the state of the excitation; it directly controls the efficiency and temporal evolution of nonlinear energy transfer.

Building on this mechanism, we demonstrated a phase-programmable nonlinear logic element in which two localized excitations serve as inputs and a central nanoparticle acts as a read-out node. The continuous dependence of the read-out amplitude on the relative phase reveals that the XNOR operation is not an isolated binary phenomenon, but rather a thresholded manifestation of a broader continuous nonlinear response. Equal input phases enhance energy localization at the central nanoparticle, whereas opposite phases suppress it, producing a clear distinction between the two logical output states.

More generally, these results establish phase-programmable nonlinear energy localization as the central functional principle of the proposed system. The logical XNOR operation represents one selected digital operating regime of this continuous phase-dependent response, while intermediate phase values provide access to analog control of the localization efficiency. This dual analog--digital character offers a route toward reconfigurable magnonic architectures in which phase can be used not only to encode information but also to continuously control nonlinear energy transfer between localized modes.

The proposed mechanism operates without an external magnetic bias field and relies on intrinsic dipolar coupling and magnetic nonlinearity. Although the present study is a numerical proof of concept, the phase-controlled response provides a basis for exploring more complex logic functions and reconfigurable nonlinear magnonic networks. Future work should address the robustness of the phase-dependent states against thermal fluctuations, fabrication-induced geometrical disorder, variations in material parameters, and imperfections in excitation and read-out. Experimental investigation of these effects will be essential for assessing the scalability and practical operating limits of phase-programmable nonlinear magnonic devices.

\begin{acknowledgement}

The work was carried out within the framework of State Assignments No. 075-00188-26-00.

\end{acknowledgement}

\begin{suppinfo}

Analytical derivations of the dimensionless Landau-Lifshitz-Gilbert equations; justification of the macrospin approximation with energy scale estimates; analytical solution for an isolated nanoparticle in the anticontinuum limit; linear spin-wave spectrum of the dipolarly coupled chain; effective field approximation for a single excited particle and breather lifetime estimate (PDF).

Animation of the magnetization dynamics: the central particle is initially excited with \(m_{z}(t=0)=0.9\) with $\alpha = 0.01$ (MP4).

Animation of the magnetization dynamics: the central particle is initially excited with \(m_{z}(t=0)=0.9\) with $\alpha = 0$ (MP4).

Animation of the magnetization dynamics: the central particle is initially excited with \(m_{z}(t=0)=0.8\) with $\alpha = 0.01$ (MP4).

Animation of the magnetization dynamics: two particles ($n$ = 15, 16) are initially excited with $\mathbf{m}_{15}(0) = \bigl(\sqrt{1-0.8^2},\;0,\; 0.8\bigr),  \mathbf{m}_{16}(0) = \bigl(\sqrt{1-0.8^2},\;0,\; 0.8\bigr)$ (MP4).

Animation of the magnetization dynamics: two particles ($n$ = 15, 16) are initially excited with $\mathbf{m}_{15}(0) = \bigl(\sqrt{1-0.8^2},\;0,\; 0.8\bigr),  \mathbf{m}_{16}(0) = \bigl(\sqrt{1-0.8^2},\;0.8,\;0\bigr)$ (MP4).

Animation of the magnetization dynamics: two particles ($n$ = 15, 16) are initially excited with $\mathbf{m}_{15}(0) = \bigl(\sqrt{1-0.8^2},\;0,\; 0.8\bigr),  \mathbf{m}_{16}(0) = \bigl(\sqrt{1-0.8^2},\;0,\; -0.8\bigr)$ (MP4).

Animation of the magnetization dynamics: two particles ($n$ = 14, 16) neighboring to the central one ($n$ = 15) are initially excited with $\mathbf{m}_{14}(0) = \bigl(\sqrt{1-0.8^2},\;0,\; 0.8\bigr),  \mathbf{m}_{16}(0) = \bigl(\sqrt{1-0.8^2},\;0,\; 0.8\bigr)$ (MP4).

Animation of the magnetization dynamics: two particles ($n$ = 14, 16) neighboring to the central one ($n$ = 15) are initially excited with $\mathbf{m}_{14}(0) = \bigl(\sqrt{1-0.8^2},\;0,\; 0.8\bigr),  \mathbf{m}_{16}(0) = \bigl(\sqrt{1-0.8^2},\;0.8,\;0\bigr)$ (MP4).

Animation of the magnetization dynamics: two particles ($n$ = 14, 16) neighboring to the central one ($n$ = 15) are initially excited with $\mathbf{m}_{14}(0) = \bigl(\sqrt{1-0.8^2},\;0,\; 0.8\bigr),  \mathbf{m}_{16}(0) = \bigl(\sqrt{1-0.8^2},\;0,\; -0.8\bigr)$ (MP4).

\end{suppinfo}

\bibliography{achemso-demo}

@article{Aubry_PhysD_1997,
title = {Breathers in nonlinear lattices: Existence, linear stability and quantization},
journal = {Physica D: Nonlinear Phenomena},
volume = {103},
number = {1},
pages = {201-250},
year = {1997},
note = {Lattice Dynamics},
issn = {0167-2789},
doi = {https://doi.org/10.1016/S0167-2789(96)00261-8},
url = {https://www.sciencedirect.com/science/article/pii/S0167278996002618},
author = {Serge Aubry}
}

@article{Flach_PhysRep_2008,
title = {Discrete breathers — Advances in theory and applications},
journal = {Physics Reports},
volume = {467},
number = {1},
pages = {1-116},
year = {2008},
issn = {0370-1573},
doi = {https://doi.org/10.1016/j.physrep.2008.05.002},
url = {https://www.sciencedirect.com/science/article/pii/S0370157308001580},
author = {Sergej Flach and Andrey V. Gorbach}
}

@article{Lai_PhysRep_1999,
title = {Nonlinear nanoscale localization of magnetic excitations in atomic lattices},
journal = {Physics Reports},
volume = {314},
number = {3},
pages = {147-236},
year = {1999},
issn = {0370-1573},
doi = {https://doi.org/10.1016/S0370-1573(98)00090-8},
url = {https://www.sciencedirect.com/science/article/pii/S0370157398000908},
author = {R. Lai and A.J. Sievers},
}

@article{Schwarz_PhysRevLett_1999,
  title = {Experimental Generation and Observation of Intrinsic Localized Spin Wave Modes in an Antiferromagnet},
  author = {Schwarz, U. T. and English, L. Q. and Sievers, A. J.},
  journal = {Phys. Rev. Lett.},
  volume = {83},
  issue = {1},
  pages = {223--226},
  numpages = {0},
  year = {1999},
  month = {Jul},
  publisher = {American Physical Society},
  doi = {10.1103/PhysRevLett.83.223},
  url = {https://link.aps.org/doi/10.1103/PhysRevLett.83.223}
}

@article{Sato_Nature_2004,
  title={Direct observation of the discrete character of intrinsic localized modes in an antiferromagnet},
  author={Sato, M and Sievers, AJ},
  journal={Nature},
  volume={432},
  number={7016},
  pages={486--488},
  year={2004},
  publisher={Nature Publishing Group UK London}
}

@article{Zolotaryuk_PhysRevB_2001,
  title = {Discrete breathers in classical spin lattices},
  author = {Zolotaryuk, Y. and Flach, S. and Fleurov, V.},
  journal = {Phys. Rev. B},
  volume = {63},
  issue = {21},
  pages = {214422},
  numpages = {12},
  year = {2001},
  month = {May},
  publisher = {American Physical Society},
  doi = {10.1103/PhysRevB.63.214422},
  url = {https://link.aps.org/doi/10.1103/PhysRevB.63.214422}
}

@article{Khalack_Chaos_2003,
    author = {Khalack, J. M. and Zolotaryuk, Y. and Christiansen, P. L.},
    title = {Discrete breathers in classical ferromagnetic lattices with easy-plane anisotropy},
    journal = {Chaos: An Interdisciplinary Journal of Nonlinear Science},
    volume = {13},
    number = {2},
    pages = {683--692},
    year = {2003},
    month = {06},
    issn = {1054-1500},
    doi = {10.1063/1.1573611},
}

@article{Djoufack_Chaos_2016,
    author = {Djoufack, Z. I. and Tala-Tebue, E. and Nguenang, J. P. and Kenfack-Jiotsa, A.},
    title = {Quantum soliton in 1D Heisenberg spin chains with Dzyaloshinsky-Moriya and next-nearest-neighbor interactions},
    journal = {Chaos: An Interdisciplinary Journal of Nonlinear Science},
    volume = {26},
    number = {10},
    pages = {103110},
    year = {2016},
    month = {10},
    issn = {1054-1500},
    doi = {10.1063/1.4965423},
    url = {https://doi.org/10.1063/1.4965423},
    eprint = {https://pubs.aip.org/aip/cha/article-pdf/doi/10.1063/1.4965423/13327360/103110\_1\_online.pdf},
}

@article{Bostrem_PhysRevB_2021,
  title = {Dark discrete breather modes in a monoaxial chiral helimagnet with easy-plane anisotropy},
  author = {Bostrem, I. G. and Ekomasov, E. G. and Kishine, J. and Ovchinnikov, A. S. and Sinitsyn, Vl. E.},
  journal = {Phys. Rev. B},
  volume = {104},
  issue = {21},
  pages = {214420},
  numpages = {12},
  year = {2021},
  month = {Dec},
  publisher = {American Physical Society},
  doi = {10.1103/PhysRevB.104.214420},
  url = {https://link.aps.org/doi/10.1103/PhysRevB.104.214420}
}

@article{Dzian_JETP_2013,
  title={Collective oscillations of the magnetic moments of a chain of spherical magnetic nanoparticles with uniaxial magnetic anisotropy},
  author={Dzian, SA and Ivanov, BA},
  journal={Journal of Experimental and Theoretical Physics},
  volume={116},
  number={6},
  pages={975--979},
  year={2013},
  publisher={Springer}
}

@article{Ambarov_PhysRevE_2023,
  title = {Influence of field amplitude and dipolar interactions on the dynamic response of immobilized magnetic nanoparticles: Perpendicular mutual alignment of an alternating magnetic field and the easy axes},
  author = {Ambarov, Alexander V. and Zverev, Vladimir S. and Elfimova, Ekaterina A.},
  journal = {Phys. Rev. E},
  volume = {107},
  issue = {2},
  pages = {024601},
  numpages = {11},
  year = {2023},
  month = {Feb},
  publisher = {American Physical Society},
  doi = {10.1103/PhysRevE.107.024601},
  url = {https://link.aps.org/doi/10.1103/PhysRevE.107.024601}
}

@article{Pylypchuk_LowTempPhys_2015,
  title={Discrete breathers in an one-dimensional array of magnetic dots},
  author={Pylypchuk, Roman L and Zolotaryuk, Yaroslav},
  journal={Low Temperature Physics},
  volume={41},
  number={9},
  pages={733--738},
  year={2015},
  publisher={AIP Publishing}
}

@article{Kuzmin_JMMM_2025_1,
title = {Influence of geometrical parameters of magnetic nanoparticles in a linear chain on the conditions for generation, structure, and properties of discrete breathers},
journal = {Journal of Magnetism and Magnetic Materials},
volume = {629},
pages = {173250},
year = {2025},
issn = {0304-8853},
doi = {https://doi.org/10.1016/j.jmmm.2025.173250},
url = {https://www.sciencedirect.com/science/article/pii/S0304885325004822},
author = {Dmitry A. Kuzmin and Igor V. Bychkov and Evgenii G. Ekomasov}
}

@article{Ozkale_ACSApplMater,
  title={Multisegmented FeCo/Cu nanowires: electrosynthesis, characterization, and magnetic control of biomolecule desorption},
  author={Ozkale, Berna and Shamsudhin, Naveen and Chatzipirpiridis, George and Hoop, Marcus and Gramm, Fabian and Chen, Xiangzhong and Marti, Xavi and Sort, Jordi and Pellicer, Eva and Pane, Salvador},
  journal={ACS applied materials \& interfaces},
  volume={7},
  number={13},
  pages={7389--7396},
  year={2015},
  publisher={ACS Publications}
}

@article{Samardak_Small,
author = {Samardak, Aleksei Yu. and Jeon, Yoo Sang and Samardak, Vadim Yu. and Kozlov, Alexey G. and Rogachev, Kirill A. and Ognev, Alexey V. and Jeong, Eunjin and Kim, Gyu Won and Ko, Min Jun and Samardak, Alexander S. and Kim, Young Keun},
title = {Interwire and Intrawire Magnetostatic Interactions in Fe-Au Barcode Nanowires with Alternating Ferromagnetically Strong and Weak Segments},
journal = {Small},
volume = {18},
number = {47},
pages = {2203555},
doi = {https://doi.org/10.1002/smll.202203555},
url = {https://onlinelibrary.wiley.com/doi/abs/10.1002/smll.202203555},
eprint = {https://onlinelibrary.wiley.com/doi/pdf/10.1002/smll.202203555},
year = {2022}
}

@article{Jaiswal_IEEEEmbedSysLett,
  title={A novel approach to design multiplexer using magnetic quantum-dot cellular automata},
  author={Jaiswal, Vineet and Sasamal, Trailokya Nath},
  journal={IEEE Embedded Systems Letters},
  volume={15},
  number={3},
  pages={133--136},
  year={2022},
  publisher={IEEE}
}

@article{Niemier_JPhysCondMat,
  title={Nanomagnet logic: progress toward system-level integration},
  author={Niemier, MT and Bernstein, Gary H and Csaba, G and Dingler, A and Hu, XS and Kurtz, S and Liu, S and Nahas, J and Porod, W and Siddiq, M and others},
  journal={Journal of Physics: Condensed Matter},
  volume={23},
  number={49},
  pages={493202},
  year={2011},
  publisher={IOP Publishing}
}

@article{Edwards_IEEETransCompAidDes,
  title={Physically secure logic locking with nanomagnet logic},
  author={Edwards, Alexander J and Hassan, Naimul and Arzate, Jared D and Chin, Alexander N and Bhattacharya, Dhritiman and Shihab, Mustafa M and Zhou, Peng and Hu, Xuan and Atulasimha, Jayasimha and Makris, Yiorgos and others},
  journal={IEEE Transactions on Computer-Aided Design of Integrated Circuits and Systems},
  volume={44},
  number={1},
  pages={105--118},
  year={2024},
  publisher={IEEE}
}

@article{Gypens_PhysRevAppl,
  title={Thermoplasmonic nanomagnetic logic gates},
  author={Gypens, Pieter and Leo, Na{\"e}mi and Menniti, Matteo and Vavassori, Paolo and Leliaert, Jonathan},
  journal={Physical Review Applied},
  volume={18},
  number={2},
  pages={024014},
  year={2022},
  publisher={APS}
}

@article{Khitun_JPhysD,
doi = {10.1088/0022-3727/43/26/264005},
url = {https://doi.org/10.1088/0022-3727/43/26/264005},
year = {2010},
month = {jun},
publisher = {},
volume = {43},
number = {26},
pages = {264005},
author = {Khitun, Alexander and Bao, Mingqiang and Wang, Kang L},
title = {Magnonic logic circuits},
journal = {Journal of Physics D: Applied Physics}
}

@article{
Cowburn_Science,
author = {R. P. Cowburn  and M. E. Welland },
title = {Room Temperature Magnetic Quantum Cellular Automata},
journal = {Science},
volume = {287},
number = {5457},
pages = {1466-1468},
year = {2000},
doi = {10.1126/science.287.5457.1466},
URL = {https://www.science.org/doi/abs/10.1126/science.287.5457.1466},
eprint = {https://www.science.org/doi/pdf/10.1126/science.287.5457.1466}}

@article{Kosevich_PhysRep,
title = {Magnetic Solitons},
journal = {Physics Reports},
volume = {194},
number = {3},
pages = {117-238},
year = {1990},
issn = {0370-1573},
doi = {https://doi.org/10.1016/0370-1573(90)90130-T},
url = {https://www.sciencedirect.com/science/article/pii/037015739090130T},
author = {A.M. Kosevich and B.A. Ivanov and A.S. Kovalev}
}

@article{Khymyn_PRB,
  title = {Transformation of spin current by antiferromagnetic insulators},
  author = {Khymyn, Roman and Lisenkov, Ivan and Tiberkevich, Vasil S. and Slavin, Andrei N. and Ivanov, Boris A.},
  journal = {Phys. Rev. B},
  volume = {93},
  issue = {22},
  pages = {224421},
  numpages = {7},
  year = {2016},
  month = {Jun},
  publisher = {American Physical Society},
  doi = {10.1103/PhysRevB.93.224421},
  url = {https://link.aps.org/doi/10.1103/PhysRevB.93.224421}
}

@article{Campbell_PhysToday,
  title={Localizing energy through nonlinearity and discreteness},
  author={Campbell, David K and Flach, Sergej and Kivshar, Yuri S},
  journal={Physics Today},
  volume={57},
  number={1},
  pages={43--49},
  year={2004},
  publisher={American Institute of Physics}
}

@article{Edwards_CommPhys,
  title={Passive frustrated nanomagnet reservoir computing},
  author={Edwards, Alexander J and Bhattacharya, Dhritiman and Zhou, Peng and McDonald, Nathan R and Misba, Walid Al and Loomis, Lisa and Garc{\'\i}a-S{\'a}nchez, Felipe and Hassan, Naimul and Hu, Xuan and Chowdhury, Md Fahim and others},
  journal={Communications Physics},
  volume={6},
  number={1},
  pages={215},
  year={2023},
  publisher={Nature Publishing Group UK London}
}

@article{Bhanja_NatNanotechn,
  title={Non-Boolean computing with nanomagnets for computer vision applications},
  author={Bhanja, Sanjukta and Karunaratne, DK and Panchumarthy, Ravi and Rajaram, Srinath and Sarkar, Sudeep},
  journal={Nature nanotechnology},
  volume={11},
  number={2},
  pages={177--183},
  year={2016},
  publisher={Nature Publishing Group UK London}
}

@article{Imre_Science,
author = {A. Imre  and G. Csaba  and L. Ji  and A. Orlov  and G. H. Bernstein  and W. Porod },
title = {Majority Logic Gate for Magnetic Quantum-Dot Cellular Automata},
journal = {Science},
volume = {311},
number = {5758},
pages = {205-208},
year = {2006},
doi = {10.1126/science.1120506},
URL = {https://www.science.org/doi/abs/10.1126/science.1120506},
eprint = {https://www.science.org/doi/pdf/10.1126/science.1120506}}

@article{Stenning_ACSNano,
  title={Magnonic bending, phase shifting and interferometry in a 2D reconfigurable nanodisk crystal},
  author={Stenning, Kilian D and Gartside, Jack C and Dion, Troy and Vanstone, Alexander and Arroo, Daan M and Branford, Will R},
  journal={ACS nano},
  volume={15},
  number={1},
  pages={674--685},
  year={2020},
  publisher={ACS Publications}
}

@article{Gallardo_ACSNano,
author = {Gallardo, Rodolfo and Weigand, Markus and Schultheiss, Katrin and Kakay, Attila and Mattheis, Roland and Raabe, J{\"o}rg and Sch{\"u}tz, Gisela and Deac, Alina and Lindner, J{\"u}rgen and Wintz, Sebastian},
title = {Coherent Magnons with Giant Nonreciprocity at Nanoscale Wavelengths},
journal = {ACS Nano},
volume = {18},
number = {7},
pages = {5249-5257},
year = {2024},
doi = {10.1021/acsnano.3c08390},
    note ={PMID: 38314709},

URL = { 
    
        https://doi.org/10.1021/acsnano.3c08390
    
    

},
eprint = { 
    
        https://doi.org/10.1021/acsnano.3c08390
    
    

}

}

@article{Khitun_APL,
  title={Magnonic memory and logic devices: From proposal to device},
  author={Khitun, Alexander},
  journal={Applied Physics Letters},
  volume={127},
  number={2},
  year={2025},
  publisher={AIP Publishing}
}

@article{Kohda_APL,
  title={Perspective on spin-based wave-parallel computing},
  author={Kohda, Makoto and Seki, Takeshi and Yuminaka, Yasushi and Uemura, Tetsuya and Kikuchi, Keito and Salis, Gian},
  journal={Applied Physics Letters},
  volume={123},
  number={19},
  year={2023},
  publisher={AIP Publishing}
}

@article{Zenbaa_SciAdv,
  title={Realization of inverse-design magnonic logic gates},
  author={Zenbaa, Noura and Majcen, Fabian and Abert, Claas and Bruckner, Florian and Mauser, Norbert J and Schrefl, Thomas and Wang, Qi and Suess, Dieter and Chumak, Andrii V},
  journal={Science Advances},
  volume={11},
  number={21},
  pages={eadu9032},
  year={2025},
  publisher={American Association for the Advancement of Science}
}

@ARTICLE{Chumak_NatPh,
       author = {{Chumak}, A.~V. and {Vasyuchka}, V.~I. and {Serga}, A.~A. and {Hillebrands}, B.},
        title = "{Magnon spintronics}",
      journal = {Nature Physics},
         year = 2015,
        month = jun,
       volume = {11},
       number = {6},
        pages = {453-461},
          doi = {10.1038/nphys3347},
       adsurl = {https://ui.adsabs.harvard.edu/abs/2015NatPh..11..453C}
}

@article{Lenk_PhysRep,
title = {The building blocks of magnonics},
journal = {Physics Reports},
volume = {507},
number = {4},
pages = {107-136},
year = {2011},
issn = {0370-1573},
doi = {https://doi.org/10.1016/j.physrep.2011.06.003},
url = {https://www.sciencedirect.com/science/article/pii/S0370157311001694},
author = {B. Lenk and H. Ulrichs and F. Garbs and M. Münzenberg}
}

@article{Kuzmin_JMMM_2025_2,
title = {Dissipation-driven decay of discrete breathers and spin-wave emission in magnetic nanoparticle chains},
journal = {Journal of Magnetism and Magnetic Materials},
volume = {638},
pages = {173716},
year = {2026},
issn = {0304-8853},
doi = {https://doi.org/10.1016/j.jmmm.2025.173716},
url = {https://www.sciencedirect.com/science/article/pii/S0304885325009503},
author = {Dmitry A. Kuzmin and Igor V. Bychkov and Evgenii G. Ekomasov and Ildus F. Sharafullin}
}

@Article{Virtanen_NatMeth_2020,
author={Virtanen, Pauli
and Gommers, Ralf
and Oliphant, Travis E.
and Haberland, Matt
and Reddy, Tyler
and Cournapeau, David
and Burovski, Evgeni
and Peterson, Pearu
and Weckesser, Warren
and Bright, Jonathan
and van der Walt, St{\'e}fan J.
and Brett, Matthew
and Wilson, Joshua
and Millman, K. Jarrod
and Mayorov, Nikolay
and Nelson, Andrew R. J.
and Jones, Eric
and Kern, Robert
and Larson, Eric
and Carey, C. J.
and Polat, {\.{I}}lhan
and Feng, Yu
and Moore, Eric W.
and VanderPlas, Jake
and Laxalde, Denis
and Perktold, Josef
and Cimrman, Robert
and Henriksen, Ian
and Quintero, E. A.
and Harris, Charles R.
and Archibald, Anne M.
and Ribeiro, Ant{\^o}nio H.
and Pedregosa, Fabian
and van Mulbregt, Paul
and Vijaykumar, Aditya
and Bardelli, Alessandro Pietro
and Rothberg, Alex
and Hilboll, Andreas
and Kloeckner, Andreas
and Scopatz, Anthony
and Lee, Antony
and Rokem, Ariel
and Woods, C. Nathan
and Fulton, Chad
and Masson, Charles
and H{\"a}ggstr{\"o}m, Christian
and Fitzgerald, Clark
and Nicholson, David A.
and Hagen, David R.
and Pasechnik, Dmitrii V.
and Olivetti, Emanuele
and Martin, Eric
and Wieser, Eric
and Silva, Fabrice
and Lenders, Felix
and Wilhelm, Florian
and Young, G.
and Price, Gavin A.
and Ingold, Gert-Ludwig
and Allen, Gregory E.
and Lee, Gregory R.
and Audren, Herv{\'e}
and Probst, Irvin
and Dietrich, J{\"o}rg P.
and Silterra, Jacob
and Webber, James T.
and Slavi{\v{c}}, Janko
and Nothman, Joel
and Buchner, Johannes
and Kulick, Johannes
and Sch{\"o}nberger, Johannes L.
and de Miranda Cardoso, Jos{\'e} Vin{\'i}cius
and Reimer, Joscha
and Harrington, Joseph
and Rodr{\'i}guez, Juan Luis Cano
and Nunez-Iglesias, Juan
and Kuczynski, Justin
and Tritz, Kevin
and Thoma, Martin
and Newville, Matthew
and K{\"u}mmerer, Matthias
and Bolingbroke, Maximilian
and Tartre, Michael
and Pak, Mikhail
and Smith, Nathaniel J.
and Nowaczyk, Nikolai
and Shebanov, Nikolay
and Pavlyk, Oleksandr
and Brodtkorb, Per A.
and Lee, Perry
and McGibbon, Robert T.
and Feldbauer, Roman
and Lewis, Sam
and Tygier, Sam
and Sievert, Scott
and Vigna, Sebastiano
and Peterson, Stefan
and More, Surhud
and Pudlik, Tadeusz
and Oshima, Takuya
and Pingel, Thomas J.
and Robitaille, Thomas P.
and Spura, Thomas
and Jones, Thouis R.
and Cera, Tim
and Leslie, Tim
and Zito, Tiziano
and Krauss, Tom
and Upadhyay, Utkarsh
and Halchenko, Yaroslav O.
and V{\'a}zquez-Baeza, Yoshiki
and 1.0 Contributors, SciPy},
title={SciPy 1.0: fundamental algorithms for scientific computing in Python},
journal={Nature Methods},
year={2020},
month={Mar},
day={01},
volume={17},
number={3},
pages={261-272},
issn={1548-7105},
doi={10.1038/s41592-019-0686-2},
url={https://doi.org/10.1038/s41592-019-0686-2}
}

@article{Nikitov_Physics-Uspekhi,
	author = {S. A. Nikitov and A. R. Safin and D. V. Kalyabin and A. V. Sadovnikov and E. N. Beginin and M. V. Logunov and M. A. Morozova and S. A. Odintsov and S. A. Osokin and A. Yu. Sharaevskaya and Yu. P. Sharaevsky and A. I. Kirilyuk},
	title = {Dielectric magnonics: from gigahertz to terahertz},
	publisher = {Physics-Uspekhi},
	year = {2020},
	journal = {Phys. Usp.},
	volume = {63},
	number = {10},
	pages = {945-974},
	url = {https://ufn.ru/en/articles/2020/10/a/},
	doi = {10.3367/UFNe.2019.07.038609}
}

@article{Dmitriev_Physics-Uspekhi,
	author = {S. V. Dmitriev and E. A. Korznikova and J. A. Baimova and M. G. Velarde},
	title = {Discrete breathers in crystals},
	publisher = {Physics-Uspekhi},
	year = {2016},
	journal = {Phys. Usp.},
	volume = {59},
	number = {5},
	pages = {446-461},
	url = {https://ufn.ru/en/articles/2016/5/b/},
	doi = {10.3367/UFNe.2016.02.037729}
}

@article{Bostrem_PhysRevB,
  title = {Whitham's theory of envelope solitary waves in a monoaxial chiral helimagnet},
  author = {Bostrem, I. G. and Ovchinnikov, A. S. and Malyutin, M. S. and Ekomasov, E. G. and Kishine, J.},
  journal = {Phys. Rev. B},
  volume = {112},
  issue = {22},
  pages = {224422},
  numpages = {14},
  year = {2025},
  month = {Dec},
  publisher = {American Physical Society},
  doi = {10.1103/fxcd-trqv},
  url = {https://link.aps.org/doi/10.1103/fxcd-trqv}
}

@article{Chen_IEEETransMagn,
  title={Demagnetizing factors for cylinders},
  author={Chen, D-X and Brug, James A and Goldfarb, Ronald B},
  journal={IEEE Transactions on magnetics},
  volume={27},
  number={4},
  pages={3601--3619},
  year={1991},
  publisher={IEEE}
}

@article{Lee_JOpenSourceSoft, 
   doi = {10.21105/joss.01237}, 
   url = {https://doi.org/10.21105/joss.01237}, 
   year = {2019}, publisher = {The Open Journal}, 
   volume = {4}, 
   number = {36}, 
   pages = {1237}, 
   author = {Lee, Gregory R. and Gommers, Ralf and Waselewski, Filip and Wohlfahrt, Kai and O'Leary, Aaron}, 
   title = {PyWavelets: A Python package for wavelet analysis}, 
   journal = {Journal of Open Source Software} }

@ARTICLE{Gilbert2004,
  author={Gilbert, T.L.},
  journal={IEEE Transactions on Magnetics}, 
  title={A phenomenological theory of damping in ferromagnetic materials}, 
  year={2004},
  volume={40},
  number={6},
  pages={3443-3449},
  doi={10.1109/TMAG.2004.836740}}

@incollection{Bertotti2009,
title = {Chapter 2 - Basic Equations for Magnetization Dynamics},
editor = {Giorgio Bertotti and Isaak D. Mayergoyz and Claudio Serpico},
booktitle = {Nonlinear Magnetization Dynamics in Nanosystems},
publisher = {Elsevier},
address = {Oxford},
pages = {21-34},
year = {2009},
series = {Elsevier Series in Electromagnetism},
issn = {15672131},
doi = {https://doi.org/10.1016/B978-0-08-044316-4.00004-9},
url = {https://www.sciencedirect.com/science/article/pii/B9780080443164000049},
author = {Giorgio Bertotti and Isaak D. Mayergoyz and Claudio Serpico}
}

\includepdf[pages=-]{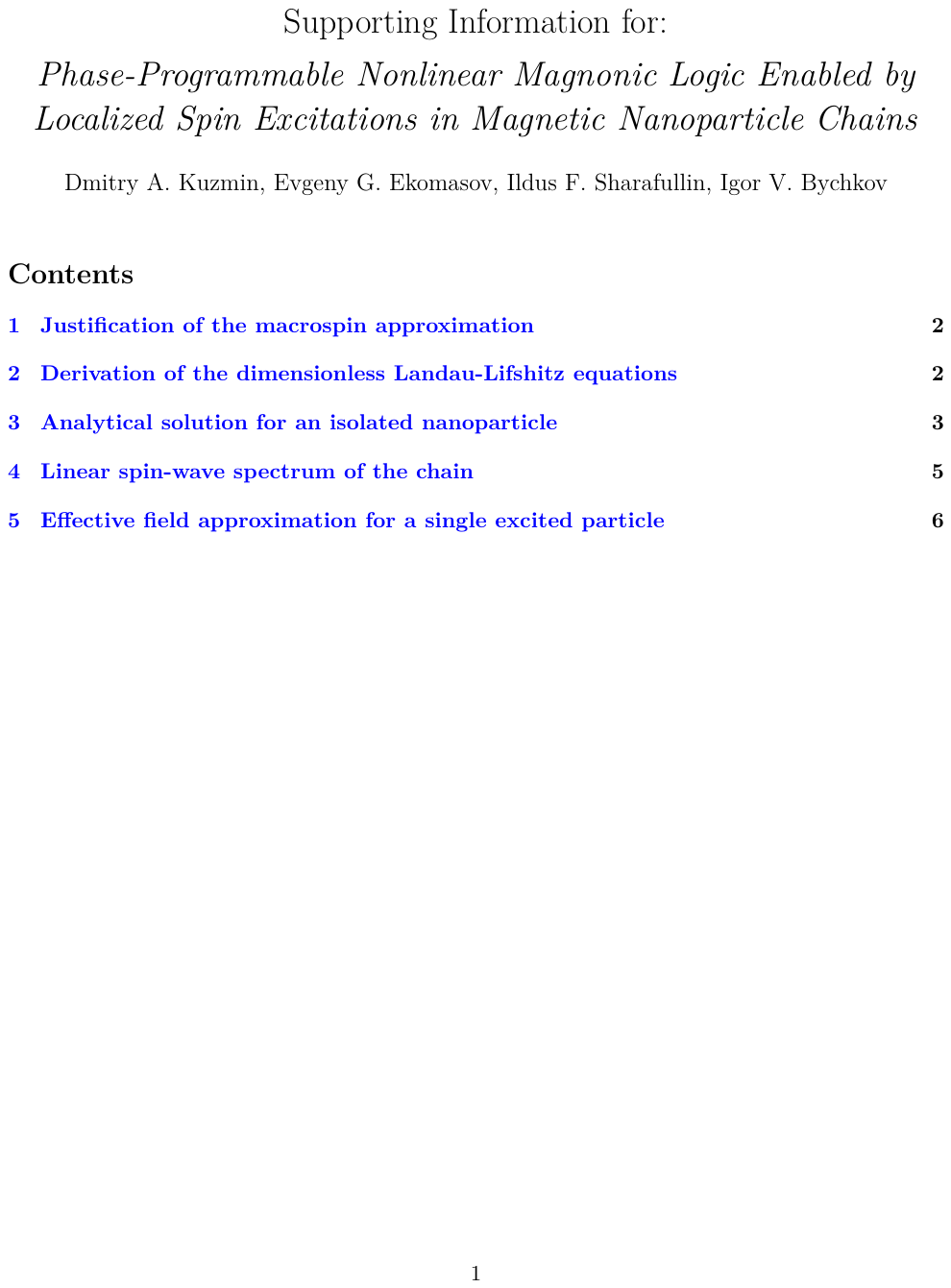}

\end{document}